\documentclass[11pt,a4paper]{article}

\usepackage[a4paper,margin=2.5cm]{geometry}
\usepackage[utf8]{inputenc}
\usepackage[T1]{fontenc}
\usepackage{lmodern}
\usepackage{amsmath,amssymb}
\usepackage{tabularx}
\usepackage{ragged2e}
\usepackage{array}
\usepackage{xltabular}
\usepackage{url}
\usepackage{tikz}
\usetikzlibrary{arrows.meta,fit,positioning}
\usepackage[numbers,sort&compress]{natbib}
\usepackage[colorlinks=true,linkcolor=blue,citecolor=blue,urlcolor=blue]{hyperref}
\usepackage{orcidlink}
\ifdefined\DeclareUnicodeCharacter\DeclareUnicodeCharacter{2228}{\ensuremath{\vee}}\fi

\title{Formalising Computability and Complexity Theory in Interactive Theorem Provers: Models, Methods, and Emerging Directions}

\author{Setareh Harfi\,\orcidlink{0009-0005-2509-5231} \qquad Hadi Shafei\,\orcidlink{0009-0004-1483-6674}\\[1ex]
\small School of Computing and Engineering, University of Huddersfield\\
\small Queensgate, Huddersfield HD1 3DH, United Kingdom\\
\small \texttt{setareh.harfi@hud.ac.uk}, \texttt{h.shafei@hud.ac.uk}}

\date{}

\begin{document}

\maketitle

\begin{abstract}
Interactive theorem provers are now mature tools for high-assurance reasoning, but their application to computability and complexity theory raises distinctive challenges: the choice of how to represent computation affects both the structure of mechanised proofs and the treatment of resource bounds. This survey analyses mechanisations of computability and complexity theory along three structural dimensions: operational fidelity, compositionality and cost semantics. We cover universal machines, undecidability, reductions, Kolmogorov complexity, the Cook--Levin theorem, resource-bounded simulations, hierarchy and gap theorems, descriptive and implicit complexity, and circuit lower bounds, compare the developments along the three dimensions, and map the verified translations between models of computation. Reasoning directly about machine steps makes proofs hard to compose; the Rocq proof of the Cook--Levin theorem avoids this by implementing the reduction functions and analysing their running times in the weak call-by-value $\lambda$-calculus $L$. Its verified polynomial-time equivalence with Turing machines relates those bounds to the conventional machine model. We identify the transfer of resource bounds across models as a recurring obstacle and outline a research agenda centred on verified translations, compositional cost semantics and reusable formal libraries.

\end{abstract}

\section{Introduction} \label{sec:introduction}

The pursuit of mechanical certainty in mathematics dates back to the early twentieth century and David Hilbert's Programme \cite{hilbert1928grundlagen}, which envisioned the complete formalisation of mathematics within a fixed axiomatic framework \cite{Hilbert1902, HilbertAckermann1928}. Although Gödel's incompleteness theorems revealed fundamental limits to this ambition \cite{godel1931formal, smith2013introduction}, modern proof assistants realise an important practical part of Hilbert's vision by checking formal derivations against a small, trusted logical core.

Within machine-checked reasoning, theorem provers are commonly divided into two classes: automated theorem provers (ATPs) and interactive theorem provers (ITPs). ATPs, such as Otter \cite{mccune1994otter} and E \cite{schulz2002brainiac}, aim for autonomous proof search and have found strong success in industrial hardware and software verification \cite{nawaz2019survey, portoraro2024automated}, though their direct impact on deep mathematical formalisation remains comparatively limited. ITPs, by contrast, combine human-guided proof development with machine-checked verification. Over the past two decades, they have matured into capable environments for mechanising landmark mathematics, including the Four-Colour Theorem \cite{gonthier2005computer, gonthier2008formal}, the Feit--Thompson Theorem \cite{gonthier2013machine}, and the Kepler Conjecture \cite{hales2017formal, hales2024formal}, alongside critical software infrastructure such as the CompCert compiler \cite{leroy2009formal, leroy2016compcert} and the seL4 microkernel \cite{klein2009sel4, heiser2020sel4}.

Even with these milestones, applying ITPs to computability and complexity theory introduces distinctive conceptual and foundational hurdles. When a development uses an explicit model of computation, it must formalise the programs, operational semantics and encodings on which its proofs depend. Complexity theory adds a resource-sensitive layer. For example, a verified simulation used to transfer a time or space bound must account for its overhead.

Consequently, the choice of computational model shapes the entire formalisation effort. Low-level machine models align naturally with classical resource measures, yet they make large-scale proofs cumbersome. Higher-level functional or synthetic frameworks offer modularity and integrate naturally with type-theoretic proof assistants, though they require extra machinery to capture explicit resource bounds. Mechanised complexity theory therefore depends not just on picking a single model, but on managing the interaction between operational behaviour, abstraction, and resource accounting.

This survey offers a structured, analytical account of mechanised computability and complexity theory in interactive theorem provers. Rather than cataloguing systems in isolation, we organise the literature around three recurring structural dimensions: \emph{operational fidelity}, \emph{compositionality}, and \emph{cost semantics}. Operational fidelity concerns how explicitly a formal model captures the step-by-step execution of a computation; compositionality captures the extent to which computations and correctness proofs can be built modularly from simpler parts; and cost semantics encompasses the mechanisms used to define, analyse, and transport bounds on computational resources across reductions and models.

Looking at the field through these dimensions helps explain why mechanised computability theory has matured faster than mechanised complexity theory. Undecidability and universal constructions can often be developed in abstract or synthetic settings, whereas transferring a complexity bound between models requires an account of how the change of representation affects the bound. Such proofs expose gaps between operational models and existing proof-assistant libraries.

The contributions of this survey are fourfold:
\begin{enumerate}
    \item \textbf{Comparative synthesis of mechanised computability:} We examine Turing-machine, $\lambda$-calculus, and synthetic formalisations across universal machines, undecidability, reduction frameworks, and Kolmogorov complexity.
    \item \textbf{Survey of mechanised complexity:} We chart the emerging landscape of resource-bounded formalisations, spanning asymptotic reasoning, hierarchy and gap theorems, $\text{NP}$-completeness and $\text{NP}$-hardness results (including the Cook--Levin theorem), descriptive and implicit complexity, and circuit lower bounds.
    \item \textbf{Structural taxonomy and translation mapping:} We compare the surveyed developments along our three dimensions, map verified translations between computational models (Figure~\ref{fig:translations}), and isolate the certified transport of resource bounds as a central technical bottleneck.
    \item \textbf{Research agenda:} We outline open challenges and future directions centred on verified model translations, compositional cost semantics, certified bridges between abstract and operational frameworks, and reusable libraries supported by interoperability and AI-assisted proof development.
\end{enumerate}

\paragraph*{Related surveys.} Existing surveys address neighbouring questions: theorem provers used in formal methods \cite{nawaz2019survey}, the history of interactive theorem proving \cite{harrison2014history}, the engineering of formally verified software \cite{ringer2019qed}, partial and general recursion in proof assistants \cite{bove2016partiality}, and deep learning for theorem proving \cite{li2024survey}. Within computability theory, Forster's thesis \cite{forster2021thesis} and the Library of Undecidable Problems \cite{forster2020coq} give unified accounts of Rocq developments, but they concern a single proof assistant and do not treat complexity theory. To our knowledge, no previous survey is devoted to mechanised computability and complexity theory across proof assistants, and none surveys the mechanisation of complexity theory. This survey addresses that gap.

\paragraph*{Scope.} We cover mechanisations, in interactive theorem provers, of models of computation and the verified translations between them, of computability-theoretic results, and of complexity-theoretic results such as complexity classes, reductions, resource-bounded simulations, hierarchy theorems and lower bounds, together with the infrastructure that supports them. We exclude three neighbouring areas. The first is the verification of the running time of individual algorithms and data structures, for example with time credits in separation logic \cite{gueneau2018fistful,chargueraud2019unionfind}, with refinement that tracks running time \cite{haslbeck2019refinement} or with mechanised solutions of divide-and-conquer recurrences \cite{eberl2017divide}; these works analyse particular programs under a cost model taken as given, whereas we are concerned with models of computation and classes of problems. The second is automata theory, formal-language theory and programming-language metatheory, except where an automaton or a language serves as a model of computation. The third is results checked only by automated theorem provers or SAT solvers; automated provers appear here only as sources of automation for interactive ones. 

\paragraph*{Limitations of coverage.} This survey concentrates on Rocq, Isabelle/$\text{HOL}$ and Lean, which together account for most of the developments reviewed here. Developments in other systems, such as $\text{HOL4}$, Matita, ACL2 and Istari, are included where relevant, whereas the libraries of Agda, PVS, $\text{HOL}$ Light and Mizar were not searched separately. A single line of work around the Library of Undecidable Problems \cite{forster2020coq} represents a substantial share of the computability developments examined, and the prominence given to Rocq reflects this distribution in the literature rather than a judgement of relative importance. Regarding eligibility, the survey focuses primarily on peer-reviewed, published scholarship identified up to October 2026. A small number of preprints and software releases are also included where they capture emerging results, proof assistants or infrastructure not otherwise represented, while unrefereed developments lacking an accompanying peer-reviewed publication or independent verification generally fall outside our primary scope. Accordingly, any observations that a topic has not yet been mechanised refer strictly to the literature within these boundaries.

The remainder of the paper is organised as follows. Section~\ref{sec:foundations} reviews the features of logical foundations and proof assistants that matter for mechanising computation. Section~\ref{sec:computability} examines mechanised developments in computability theory, focusing on Turing machines, $\lambda$-calculus frameworks and synthetic approaches. Section~\ref{sec:complexity} surveys formalisation efforts in computational complexity theory, identifies major technical obstacles and discusses emerging opportunities and enabling infrastructure. Finally, Section~\ref{sec:conclusion} synthesises the main findings and identifies the central requirements for a more mature and reusable mechanised foundation for computability and complexity theory.

\section{Foundations and the Interactive Theorem Prover Landscape}\label{sec:foundations}

This section reviews only those features of proof assistants that matter for mechanising computation: how a foundation treats computational content and classical principles, and how a system's kernel, libraries and automation shape large developments. Broader comparisons of proof assistants are available elsewhere \cite{nawaz2019survey,harrison2014history}.

\subsection{Logical Foundations}

An interactive theorem prover encodes definitions and statements in a fixed logic and checks mechanically that each proof step follows from its axioms and inference rules; soundness reduces largely to the correctness of a small trusted kernel \cite{nawaz2019survey}. Three families of foundations are in use, and they differ in the respect that matters most here: whether the functions one can define carry computational content.

\subsubsection*{Set Theory}
Zermelo--Fraenkel set theory with the Axiom of Choice ($\text{ZFC}$), formulated in first-order logic, is the traditional foundation of classical mathematics \cite{enderton1977elements,jech2006set,kunen2011set}. Systems in this tradition include Mizar \cite{rudnicki1992overview}, Atelier~B \cite{lecomte2014atelier} and Isabelle/ZF \cite{paulson1990isabelle}. They align closely with mathematical practice and accommodate non-constructive reasoning naturally, but types, algebraic hierarchies and computation require additional infrastructure \cite{harrison2014history}. Since a function is simply a set of pairs, with no built-in notion of evaluation, any model of computation must be defined explicitly; set-theoretic systems play little role in the developments surveyed here.

\subsubsection*{Type Theory}

Dependent type theory organises mathematical objects by types that may depend on terms. Through the Curry--Howard correspondence, propositions are types and proofs are programs \cite{howard1980formulae}, so proof checking is type checking. Martin-L\"of Type Theory gives a constructive account of dependent types \cite{martin1984intuitionistic,nordstrom1990programming}. The Calculus of Inductive Constructions ($\text{CIC}$) extends the Calculus of Constructions with inductive types and retains an impredicative universe of propositions \cite{paulin2015introduction}. Rocq \cite{bertot2004interactive}, Lean \cite{de2015lean,demoura2021lean4}, Agda \cite{bove2009brief} and NuPRL \cite{kreitz2002nuprl} belong to the same broad family.  
For computability theory, the computational interpretation has a direct consequence: a function on the natural numbers defined by a closed term of axiom-free CIC can be evaluated effectively. This computational interpretation motivates the synthetic approach discussed in Section~\ref{subsec:synthetic}. For complexity theory, the same feature offers less help. The evaluation behaviour of type-theoretic terms does not expose their cost, complexity arguments are often classical and asymptotic, and classical axioms such as excluded middle or choice interact with computability-theoretic principles, so their use has to be tracked explicitly \cite{bauer2006first}.

\subsubsection*{Higher-Order Logic}

Higher-order logic ($\text{HOL}$) is based on the simply typed $\lambda$-calculus, with propositions as terms of Boolean type. Derivability in classical HOL is undecidable, although its simple type structure supports substantial automation \cite{nawaz2019survey,harrison2014history}. The $\text{HOL}$ family, including $\text{HOL4}$ \cite{aksoy2019introduction}, $\text{HOL}$ Light \cite{harrison1996hol} and ProofPower \cite{arthan2005z}, follows the LCF architecture \cite{milner1972logic,gordon1979edinburgh}: theorems form an abstract type whose values only the kernel's inference rules can produce, so user-written tactics and automation cannot compromise soundness \cite{harrison2001lcf}. PVS uses a typed higher-order logic with predicate subtypes, whose type checking generates proof obligations \cite{owre1992pvs}. Functions in $\text{HOL}$ need not be computable. To reason about computability, the developments reviewed here give explicit representations of machines, calculi or recursive functions.

\subsection{Proof Assistants}

Three systems account for most of the developments discussed in this survey.

Rocq, formerly Coq, implements $\text{CIC}$ \cite{paulin2015introduction}. It separates propositions from computationally relevant types, offers tactic languages such as Ltac whose resulting proof terms are checked by a small kernel, and can extract executable OCaml or Haskell code from developments. Its constructive default and extraction mechanism make it the natural setting for synthetic computability and for the certifying extraction to the $\lambda$-calculus $L$ discussed in Sections~\ref{sec:computability} and~\ref{sec:complexity}; classical reasoning and quotients are available, but require explicit axioms or libraries.

Lean is based on a variant of the same type theory, with proof-irrelevant propositions and built-in quotients, and is best known for its mathematical library Mathlib \cite{de2015lean,avigad2020mathematics}. Mathlib is developed primarily in a classical style suited to mainstream mathematics. Its computability library uses explicit models, including partial recursive functions, rather than treating arbitrary functions as computable, although Lean also supports constructive definitions and executable programs. Lean's proof-irrelevant equality is incompatible with full univalence for its native type universes, making its foundation unsuitable for a direct development of Homotopy Type Theory \cite{program2013homotopy}.

Isabelle is a generic logical framework in which object logics such as Isabelle/$\text{HOL}$ and Isabelle/ZF are instantiated \cite{harrison2014history}. It follows the LCF tradition and combines the structured proof language Isar with strong automation, notably Sledgehammer, which calls external automated provers and SMT solvers \cite{bohme2010sledgehammer}. The Archive of Formal Proofs (AFP) collects a large body of reviewed developments. Highly automated proof steps can, however, hide the low-level reasoning they discharge \cite{nawaz2019survey}.

These priorities, namely constructive foundations and extraction in Rocq, a large classical library in Lean, and classical higher-order logic with strong automation in Isabelle/$\text{HOL}$, influence which models of computation, abstraction mechanisms and treatments of cost a development adopts. They recur throughout the comparison in Section~\ref{sec:complexity}.

\subsection{Scalability and Large-Scale Formalisation}

To conclude this section, we briefly note several large-scale formalisations outside computability and complexity theory, as evidence of the scalability and maturity of modern proof assistants. Gonthier's Rocq proof of the Four-Colour Theorem \cite{gonthier2005computer,gonthier2008formal} comprises about 60,000 lines and 2,500 lemmas and uses computational reflection to discharge case analyses involving, in some instances, around 20 million cases; it is now maintained as a library built on Mathematical Components \cite{fourcolorlib}. The Rocq proof of the Feit--Thompson Odd Order Theorem \cite{gonthier2013machine}, a six-year collaborative effort, comprises more than 150,000 lines together with reusable libraries in finite group theory, linear algebra and Galois theory. The Flyspeck project \cite{hales2006formulation,hales2011revision,hales2017formal} verified Hales's proof of the Kepler conjecture in $\text{HOL}$ Light and Isabelle/$\text{HOL}$, including large collections of nonlinear inequalities and linear-programming certificates, in roughly half a million lines of proof scripts and supporting code; Hales later identified the hand translation between the two systems as a weakness of the development \cite{hales2024formal}. In systems verification, the CompCert compiler carries a machine-checked proof of semantic preservation for a large subset of C in about 100,000 lines of Rocq \cite{leroy2009formal,leroy2016compcert}, and the verification of the seL4 microkernel in Isabelle/$\text{HOL}$ required about 200,000 lines of proof and 20 person-years of effort, and was later extended to security properties \cite{klein2009sel4,klein2014comprehensive,heiser2020sel4}.

These projects provide concrete evidence of three capabilities relevant to the mechanisation of computability and complexity theory: first, the ability to scale proof development to hundreds of thousands of lines of formal code; second, the importance of reusable and well-structured libraries; and third, the capacity to integrate substantial computation and automation into machine-checked arguments. Although these achievements lie outside computability and complexity theory, they show that large-scale, technically demanding formalisation is feasible in principle. The remaining sections examine how existing foundations and ecosystems support mechanised reasoning about computation itself, especially when computational resources and complexity bounds must be treated explicitly.

\section{Formalisation in Computability Theory}\label{sec:computability}

Computability theory provides the formal framework for characterising the fundamental capabilities and limits of algorithmic solvability. Developed in the 1930s, it showed that several independently proposed formal models of computation, including Turing machines, the $\lambda$-calculus and general recursive functions, have the same expressive power. This convergence underlies the Church-Turing Thesis, which identifies these formal models with the informal notion of effective calculability. It also enables rigorous proofs of absolute limits on computation, such as the undecidability of the Halting Problem \cite{copeland2023church, robivc2020quest}.

The formalisation of these foundations in interactive theorem provers is an important foundation for machine-based approaches to mechanised complexity theory. By embedding classical models into verified logical frameworks, researchers establish a basis for executable semantics and, ultimately, for reasoning about computational resources. This section reviews formalisation efforts across three primary approaches: operational Turing machines, functional $\lambda$-calculus and synthetic computability.
 
Existing mechanisations of computability theory reflect distinct choices of computational model and reasoning discipline. At one extreme are low-level operational encodings based on Turing machines; at the other are synthetic approaches that internalise computability within the underlying logic. Between these lie structured functional models such as the $\lambda$-calculus. The following subsections examine these approaches in turn, emphasising their mechanisation strategies and their consequences for subsequent resource-sensitive developments.

\subsection{Turing Machines} \label{subsec:turing machine}

Turing machines (TMs) are a standard model of computation in both computability and complexity theory. They provide direct measures of time and space through the number of steps a computation takes and the amount of tape it uses. Verifying an algorithm at this level of detail can, however, be laborious. Even running two machines in sequence requires constructing a machine from the two components and proving that it implements their sequential composition \cite{asperti2012,forster2020verified}.

The Turing-machine models used in these formalisations differ in the number of tapes, the choice of alphabet, and the representation of the tape contents and head position. Two results recur across the developments: the construction of a universal machine and the proof that the halting problem is undecidable. We compare the formalisations along four lines: how they represent tapes, how they compose and verify machines, how they establish universality or undecidability, and which time or space bounds they prove.

The first design choice is how to represent the tape and the position of the head. Asperti and Ricciotti \cite{asperti2012,asperti2015formalization} distinguish four cases: the tape is empty, the head is immediately to the left or right of the stored contents, or it scans a symbol with a list of symbols on either side. This representation requires no distinguished blank symbol and avoids the need to identify tapes that differ only in padding by blanks. Forster et al. \cite{forster2020verified} use the same representation. Following Boolos et al. \cite{boolos2007}, Xu et al. \cite{xu2013mechanising} represent the tape by two lists of cells, each either blank or occupied. Their formalisation revealed a discrepancy between the textbook's definition of an undefined output and its treatment of a nonstandard final tape in the construction of a universal machine. Ciaffaglione \cite{ciaffaglione2015animation,ciaffaglione2016towards} represents a tape extending infinitely in both directions by a pair of coinductive streams, with the head scanning the first symbol of the right-hand stream.

The next question is how to verify a machine and reuse the proof when the machine forms part of a larger computation. Asperti and Ricciotti \cite{asperti2012,asperti2015formalization} specify machine behaviour by a relation between initial and final tapes. Weak realisability requires this relation to hold whenever the machine terminates, so termination can be proved separately. Their rules for sequencing, conditionals and while loops allow correctness proofs to follow the construction of the machine. Xu et al. \cite{xu2013mechanising} adapt Hoare logic \cite{hoare1969axiomatic} to TM programs. For sequential composition, they give rules for total correctness and for the case in which the first component terminates and the second diverges. Both rules require the first component to be well formed. Ciaffaglione \cite{ciaffaglione2016towards} uses big-step and small-step semantics to reason about terminating and diverging computations and to verify individual machines. Forster et al. \cite{forster2020verified} build a layered framework for multi-tape machines. At the level of labelled machines, realisation and termination predicates support proofs of functional correctness and bounds on space and time. Combinators then provide sequencing, branching and iteration, while lifting operations allow machines with different numbers of tapes or different alphabets to be combined. At the highest level, each tape serves as a register for an encoded value, so programs can be written and verified without referring to states or transition functions.

These developments take different routes to universality and to the undecidability of the halting problem. Asperti and Ricciotti \cite{asperti2012} construct a single-tape universal machine for their class of normal machines, whose tape alphabet is binary and whose states form an initial segment of the natural numbers. They prove that, whenever the simulator halts, its output encodes the result of the simulated computation. Their later three-tape construction \cite{asperti2015formalization} dispenses with the marks used to copy and compare strings on a single tape and establishes the converse termination property: the simulator halts whenever the simulated machine does. The authors also report correctness proofs for translations from multi-tape to single-tape machines and from single-tape to normal machines. Xu et al. \cite{xu2013mechanising} obtain a universal machine by translating a universal recursive function first into an abacus program and then into a TM program. They also prove the undecidability of the halting problem. Ciaffaglione \cite{ciaffaglione2016towards} proves undecidability using an operational account of converging and diverging computations. Forster et al. \cite{forster2020verified} construct a multi-tape universal machine in the register layer of their framework. For each fixed single-tape machine, the simulator runs in time linear in the number of simulated steps and uses at most a constant factor more space. Their verified compiler then yields single-tape universal machines with polynomial time overhead and constant-factor space overhead. Dalvit and Thiemann \cite{dalvit2022verified} verify a language-preserving translation in Isabelle/HOL for both deterministic and nondeterministic machines: a multi-tape machine running in time $O(f(n))$ is simulated by a single-tape machine in worst-case time $O(f(n)^2+n)$.

The fourth question is which resource bounds these developments establish. Dalvit and Thiemann \cite{dalvit2022verified} bound the running time of their single-tape simulation, while Forster et al. \cite{forster2020verified} establish both time and space bounds for their simulator and universal machine. The latter authors propose using the $\lambda$-calculus as a working model for mechanised complexity theory and proving simulation theorems that transfer the resulting bounds to Turing machines. Forster and Kunze \cite{forster2019certifying} had already mechanised one direction: for a fixed Turing machine, the weak call-by-value $\lambda$-calculus $L$ can simulate $k$ machine steps using a number of $\beta$-reductions linear in $k$. Building on both the TM framework and the certifying extraction to $L$, Forster et al. \cite{forster2021invariance} subsequently proved the time invariance theorem for $L$, establishing that $L$ and Turing machines simulate one another with polynomial overhead in time.

These developments illustrate how the choice of representation shapes the proof. Xu et al. \cite{xu2013mechanising} retain the machine model of Boolos et al.\ while constructing a universal machine through verified translations. Asperti and Ricciotti \cite{asperti2012,asperti2015formalization} construct their universal machine directly from simpler machines, and the use of several tapes simplifies the proof. Ciaffaglione \cite{ciaffaglione2016towards} uses coinduction to reason about divergence, while Forster et al. \cite{forster2020verified} use register programs to organise proofs of both correctness and resource bounds. A different use of the machine model is illustrated by the Rocq proof of the fifth Busy Beaver value \cite{bbchallenge2025bb5}. By classifying five-state, two-symbol machines according to their behaviour on the all-zero tape, the proof establishes that the maximum running time among those that halt is $S(5)=47{,}176{,}870$ steps. For the verification of algorithms, the TM developments reviewed here raise a further question: can one work directly in a more compositional model and still relate its computations and costs to those of a Turing machine? The $\lambda$-calculus provides one such model.

\subsection{\texorpdfstring{$\lambda$}{lambda}-Calculus}

The practical limitations of Turing machines for large-scale formal reasoning motivate the use of more structured and compositional computational models, among which the $\lambda$-calculus occupies a central position. As a minimal functional language based on abstraction and application, it expresses computation through term reduction. In the untyped $\lambda$-calculus, terms are built from variables by abstraction and application. Mechanised developments use different forms of reduction, including normal-order reduction \cite{norrish2011mechanised} and weak call-by-value reduction \cite{forster2017weak}.

The untyped $\lambda$-calculus supports recursion through self-application and fixed-point constructions and allows data and control structures to be encoded within the calculus itself. Its compositional structure allows interpreters and reductions between problems to be expressed and verified in a functional style. Forster and Smolka \cite{forster2017weak}, for example, use a step-indexed self-interpreter in their Rocq formalisation of computability theory. Explicit cost analysis still requires care, since relating the number of $\beta$-steps to Turing-machine running time requires a simulation bound \cite{forster2021invariance}.

The untyped $\lambda$-calculus, with its minimal syntax and well-developed metatheory, provides a natural foundation for mechanising core results in computability theory. Norrish \cite{norrish2011mechanised} formalises the untyped $\lambda$-calculus and the partial recursive functions in HOL4 and proves that the two models have the same computational power. He describes this development as the first mechanisation of the $\lambda$-calculus as a model of computation. The formalisation includes proofs of the recursion theorem, Rice's theorem \cite{rice1953classes}, an instance of the $s$-$m$-$n$ theorem, the existence of a universal machine, and closure properties of recursive and recursively enumerable sets.

Beyond these technical results, the work aims to replace informal inspection with machine-checked certification of computability arguments. Norrish \cite{norrish2011mechanised} notes that proving computability for systems with elaborate data types remains difficult. His equivalence proof nevertheless gives a concrete example: he encodes de Bruijn terms \cite{de1972lambda} as natural numbers and proves that substitution on the encoded terms is primitive recursive.

Building on this foundation, Catt and Norrish~\cite{catt2021formalisation} formalise Kolmogorov complexity in $\text{HOL4}$ using Norrish's $\lambda$-calculus model and universal function $\Phi$. They define the complexity of a binary string relative to a universal machine as the length of the shortest binary program that produces it. They prove that Kolmogorov complexity is uncomputable and establish the invariance theorem. They also formalise the Kraft inequality for prefix-free codes and its application to prefix-free Kolmogorov complexity, the Kolmogorov--Kraft inequality. Forster et al.~\cite{forster2022synthetic} give a synthetic treatment in Rocq, discussed in Section~\ref{subsec:synthetic}. Milovanov's Lean library \cite{milovanov2026kolmogorov} builds on Mathlib and covers plain and prefix-free complexity, algorithmic probability and Solomonoff induction.

Recursive functions also provide the basis of computability theory in Lean. Carneiro \cite{carneiro2018formalizing} formalised computability via partial recursive functions, together with encodings of data types, a universal partial recursive function, Rice's Theorem and the undecidability of the Halting Problem. This development forms part of Mathlib's computability library. It shows that the recursive-function model integrates well with a large classical library, although, like Norrish's development, it does not by itself provide a resource-sensitive cost model.

A well-studied restriction of the untyped $\lambda$-calculus is the weak call-by-value calculus $L$ used by Forster and Smolka \cite{forster2017weak}. In this model, reduction is weak because it does not proceed under abstractions, and call-by-value because a $\beta$-redex can be contracted only when its argument is an abstraction. These restrictions reflect the evaluation discipline of strict functional languages.

Despite these restrictions on reduction, $L$ is both computationally expressive and technically well behaved. It satisfies uniform confluence, which implies that all reduction sequences from a given term to normal form have the same length \cite{niehren1996functional,dal2008weak,forster2017weak}. This simplifies the construction of self-interpreters and makes the number of $\beta$-steps independent of the reduction order. The weak reduction discipline also avoids reasoning about reductions under binders, thereby reducing some of the technical overhead associated with substitution and binding. Forster and Smolka \cite{forster2017weak} use Scott encodings to represent inductive data in $L$. These properties make $L$ a useful intermediate model for formalising computability and complexity-theoretic results. For Boolean-valued computations, Forster, Kunze and Roth \cite{forster2020reasonable} show that $L$ and Turing machines can simulate each other with polynomial overhead in time and constant-factor overhead in space, measuring time in $L$ by the number of $\beta$-steps and space by the size of the largest term in the computation. Thus standard classes such as $\text{P}$, $\text{NP}$ and $\text{PSPACE}$ can be characterised directly in $L$.

Forster and Smolka \cite{forster2017weak} present a systematic formalisation of $L$ in Rocq, studying it both as a functional programming language and as a model of computation. Their development shows that $L$ is expressive enough to support key results of computability theory within a fully constructive setting. The formalisation combines Scott encodings of inductive data types with a verified step-indexed self-interpreter for $L$, which the authors use to construct an unbounded self-interpreter that recognises the class of evaluable terms. Forster's doctoral thesis \cite{forster2021thesis} later gives a unified account of computability in constructive type theory, connecting this $L$-based line of work with the synthetic approach of Section \ref{subsec:synthetic}.

Forster and Smolka \cite{forster2017weak} show that if a class of terms is decidable by an $L$ procedure, then it is functionally decidable in Rocq. Their constructive results also include Rice's theorem for $L$ and the non-recognisability of the class of total procedures. In their version of Post's theorem, a recognisable and corecognisable class is procedurally decidable provided that membership in the class is logically decidable. They also establish the equivalence between recognisability and enumerability. This development illustrates how a restricted $\lambda$-calculus can effectively bridge high-level functional reasoning and formal computability-theoretic arguments.

These developments show that $L$ supports both the mechanisation of computability-theoretic results and the analysis of time and space complexity. The weak call-by-value discipline gives $L$ a controlled operational semantics, while preserving enough structure for formal reasoning about programs and interpreters. In comparison, synthetic approaches internalise computability even further into the underlying logic, which can simplify many undecidability arguments but does not, by itself, provide explicit reasoning about computational resources.

\subsection{Synthetic Computability} \label{subsec:synthetic}

The synthetic approach in mathematics treats core notions as primitive and develops their properties axiomatically, rather than defining them through a particular analytic representation. It is historically exemplified by Euclidean geometry, where points and lines are taken as primitive notions and reasoning proceeds within the axiomatic system, without first encoding them by means of coordinates or sets of points, as in analytic geometry \cite{bauer2021synthetic}.

In modern foundations, this methodology has been extended to several areas, including Synthetic Differential Geometry and Homotopy Type Theory, where structural properties are reasoned about internally from axioms rather than by first reducing the objects of study to explicit set-theoretic constructions \cite{kock2010synthetic,kock2021new,program2013homotopy,shulman2017homotopy}. Synthetic Computability Theory adapts this perspective to computation: computability is internalised into the underlying logic, allowing one to reason as if all functions are computable, without relying explicitly on a particular model such as Turing machines \cite{bauer2021synthetic}.

Building on this tradition, Synthetic Computability Theory investigates computable functions and sets within constructive foundations \cite{bauer2006first}. In systems such as the Calculus of Inductive Constructions, which underlies Rocq, definable functions have computational content by construction. Synthetic approaches to formal undecidability exploit this feature by treating the computability of definable functions as internal to the foundation, rather than as a separate property to be established through an external machine model \cite{forster2019certified}. Bauer's axiomatic development \cite{bauer2006first} similarly treats computability as intrinsic to the underlying mathematical universe: computable functions are simply the functions, and computably enumerable sets are treated as ordinary enumerable sets. The interaction between such synthetic principles and classical axioms, including the Law of Excluded Middle, depends on the precise formulation adopted. Classical reasoning can be accommodated in some settings, but its use and consequences must be tracked explicitly.

By exploiting the intrinsic computational content of constructive definitions, synthetic developments avoid explicit machine encodings and separate computability proofs. Verification efforts can therefore focus on the essential mathematical structure of the argument rather than on external simulations in a chosen machine model. In Rocq-based developments, this yields compact and conceptually uniform mechanisations of computability-theoretic results, with definitions and proofs carried out directly in the type theory \cite{forster2023constructive}.

Work in synthetic foundations and synthetic computability has shown how substantial mathematical and computability-theoretic developments can be carried out internally in type theory and mechanised in Rocq \cite{bauer2017hott,forster2022synthetic}. In the computability-theoretic direction, Forster et al. \cite{forster2022synthetic} present a synthetic, constructive and machine-checked approach to Kolmogorov complexity in Rocq. They formalise Kolmogorov complexity not as a total function, but as a functional relation that is classically total: for every number there is, in the double-negated sense, a least description size, although such a value cannot in general be constructively extracted without contradicting the uncomputability of Kolmogorov complexity. This formulation preserves the classical intuition behind incompressibility while remaining compatible with constructive reasoning.

To support this, Forster et al. introduce the notions of random and nonrandom numbers within the synthetic setting. Nonrandom numbers are defined as those having a description shorter than their own size, while random numbers are defined as those admitting no such compression. They prove that the predicate of nonrandom numbers is simple: it is enumerable, its complement is non-finite, and its complement contains no non-finite enumerable subpredicate. This result allows them to derive the undecidability of both randomness and nonrandomness, as well as the uncomputability of Kolmogorov complexity \cite{forster2022synthetic}.

The treatment also clarifies the role of classical principles in such arguments. Forster et al. first use Markov's principle to prove that the predicate of nonrandom numbers is simple, then show how to eliminate this assumption from the proof by using a partial choice function \cite{forster2022synthetic}. This use of double-negated statements and constructive reformulation has a parallel in proof-theoretic methods for relating classical and constructive reasoning, such as the G\"odel--Gentzen double-negation translation \cite{gentzen1936widerspruchsfreiheit,godel1933intuitionistischen} and Friedman's \(A\)-translation \cite{friedman2006classically}.

The resulting Rocq development consists of around 800 lines of code, whereas Catt and Norrish's earlier $\text{HOL4}$ formalisation comprises approximately 6000 lines in total \cite{catt2021formalisation,forster2022synthetic}. Although the two developments differ in scope and proof-assistant setting, this comparison suggests that synthetic methods can substantially reduce some forms of formal overhead, especially those arising from explicit computational encodings, while preserving machine-checked precision.

Synthetic methods have also been extended beyond many-one reducibility to the structure of the Turing degrees. Forster et al. \cite{forster2023oracle} develop synthetic oracle computability in Rocq without additional axioms, define Turing reducibility through oracle computations and show that the Turing degrees form an upper semilattice. Building on this, Forster et al. \cite{kirst2024kleenepost} use an enumeration axiom for oracle-computable functionals to give a constructive proof of the Kleene--Post theorem by constructing two Turing-incomparable degrees. They also prove Post's theorem connecting the arithmetical hierarchy with iterated Turing jumps, using excluded middle for $\Sigma_n$ predicates at the corresponding level $n$. Together with the work on many-one and truth-table degrees \cite{forster2023constructive}, these developments show that synthetic computability now reaches some of the classical structural theory of degrees, not only individual undecidability results.

Beyond the core models, a parallel effort focuses on providing rigorous, machine-checked proofs of undecidability for complex logical systems. A central example is the development by Forster and Larchey-Wendling \cite{forster2019certified}, which establishes the undecidability of entailment in Intuitionistic Linear Logic (ILL) within Rocq. Their work adopts a synthetic approach to undecidability: instead of proving the computability of each reduction by interpreting it in a fixed external model such as Turing machines, they exploit the fact that functions definable in constructive type theory are computable. Undecidability is then transferred through a carefully structured chain of many-one reductions, beginning with the Post Correspondence Problem (PCP) \cite{post1946variant}, a classical combinatorial matching problem on strings, and passing through binary stack machines, Minsky machines and an elementary fragment of ILL before reaching full ILL. This strategy allows the computability requirements of the reductions to be handled synthetically, while the structural correctness of the reductions remains fully machine checked.

The core technical challenge lies in mechanising the reduction chain \cite{forster2019certified}
\[
\text{PCP} \preceq \text{BPCP} \preceq \text{iBPCP} \preceq \text{BSM} \preceq \text{MM} \preceq \text{eILL} \preceq \text{ILL},
\]
where BPCP is the binary Post Correspondence Problem, iBPCP is its variant with solutions represented by sequences of indices, and BSM and MM denote the termination problems for binary stack machines and Minsky machines, respectively \cite{forster2019certified,minsky1967computation}. The synthetic methodology emphasises verification of reduction correctness and invariants rather than separate computability arguments. A key component is a certified compiler from BSM to MM whose correctness accounts for both terminating and non-terminating behaviour, as required for an undecidability reduction. This development forms part of the Coq Library of Undecidable Problems, which in 2020 contained more than 20 problems and about 70,000 lines of code \cite{forster2020coq}. The library also includes the reduction from the Turing machine halting problem, via string rewriting, to the Post Correspondence Problem from which the ILL chain starts \cite{forster2018pcp}. Other results include the first full mechanisation of the Davis--Putnam--Robinson--Matiyasevich theorem and hence of the undecidability of Hilbert's tenth problem \cite{larchey2019hilbert}, and proofs of the undecidability of entailment in fragments of Peano arithmetic and Zermelo--Fraenkel set theory by reductions from Hilbert's tenth problem and the Post Correspondence Problem, respectively \cite{kirst2021synthetic}. Dudenhefner \cite{dudenhefner2025matching} subsequently contributed a mechanised undecidability proof for higher-order $\beta$-matching based on a restricted form of string rewriting that is simpler to verify in full detail than earlier proofs based on $\lambda$-definability.

These developments illustrate how the choice of computational model or framework affects the amount of operational detail that must be made explicit in a proof. Synthetic approaches and compositional models such as the $\lambda$-calculus, particularly weak call-by-value variants such as $L$, provide modular frameworks in which undecidability arguments and reduction chains can be mechanised with comparatively low formal overhead. In synthetic developments, computability obligations are internalised into the constructive type-theoretic setting, so that reduction proofs can focus on mathematical correctness rather than on separate simulations in a chosen machine model. In $\lambda$-calculus-based developments, the gain comes instead from compositional syntax, functional encodings and structured reasoning about reduction.

These advantages, however, come with structural limitations. Synthetic formalisations abstract away from explicit machine models, and therefore do not by themselves provide verified cost semantics. Even when equivalence with Turing-machine computation is established, deriving and certifying explicit time or space bounds typically requires additional infrastructure beyond functional correctness proofs.

\subsection{Overview of Mechanised Computability}

Existing formalisations of computability theory occupy distinct positions along a spectrum ranging from low-level operational detail to high-level compositional reasoning. Turing machines remain the standard reference model in classical theory, offering explicit and widely accepted notions of time and space complexity. Reasoning directly about tapes and machine transitions, however, can make large-scale verification technically demanding \cite{gaher2021mechanising}. In $\lambda$-calculus-based models, compositional syntax and encodings of inductive data support modular reasoning about programs \cite{forster2017weak}. Synthetic approaches simplify the verification of reductions by allowing the reduction functions to be defined directly in constructive type theory \cite{forster2019certified}.

Rather than converging to a single dominant methodology, current research therefore reflects a range of complementary approaches, each emphasising different trade-offs between operational precision, abstraction and scalability. Table \ref{tab:formalisation-summary} gives a comparative overview of the projects discussed in this section. The next section builds on this foundation by examining formalisation efforts in computational complexity theory, analysing them in terms of their underlying models, proof assistants and verification objectives.

{\small
\renewcommand{\arraystretch}{1.3}
\begin{xltabular}{\linewidth}{
    >{\RaggedRight\arraybackslash}p{3.6cm}
    >{\RaggedRight\arraybackslash}p{1.6cm}
    >{\RaggedRight\arraybackslash}p{3.0cm}
    >{\RaggedRight\arraybackslash}X
}
    \caption{Summary of Formalisation Projects in Computability Theory}
    \label{tab:formalisation-summary}\\
    \hline
    \textbf{Authors / Year} & \textbf{ITP} & \textbf{Computation Model} & \textbf{Main Focus}\\
    \hline
    \endfirsthead
    \multicolumn{4}{l}{\textit{Table~\ref{tab:formalisation-summary} (continued)}}\\
    \hline
    \textbf{Authors / Year} & \textbf{ITP} & \textbf{Computation Model} & \textbf{Main Focus}\\
    \hline
    \endhead
    \hline
    \endlastfoot
        
        Norrish, 2011 \cite{norrish2011mechanised} & 
        $\text{HOL4}$ & 
        $\lambda$-Calculus, Recursive Functions & 
        Recursion Theorem, Rice's Theorem \\
        \hline
        Asperti and Ricciotti, 2012, 2015 \cite{asperti2012, asperti2015formalization} & 
        Matita & 
        Single-tape and Multi-tape TMs & 
        UTM, multi-to-single tape (Realisability) \\
        \hline
        Xu et al., 2013 \cite{xu2013mechanising} & 
        Isabelle/$\text{HOL}$ & 
        Single-tape TMs (Binary) & 
        Halting Problem, UTM and Hoare-style reasoning for machine programs \cite{hoare1969axiomatic} \\
        \hline
        Ciaffaglione, 2016 \cite{ciaffaglione2016towards} & 
        Rocq & 
        Single-tape TMs & 
        Infinite Tapes / Halting Problem by using Coinduction and Corecursion \\
        \hline
        Forster and Smolka, 2017 \cite{forster2017weak} &
        Rocq & 
        L (Weak Call By Value $\lambda$-Calculus) & 
        Rice's Theorem, Post's Theorem, Totality and Enumerability \\
        \hline
        Forster and Larchey-Wendling, 2019 \cite{forster2019certified} &
        Rocq &
        Synthetic Model (Binary Stack Machines, Minsky Machines) &
        Undecidability of Intuitionistic Linear Logic via a Chain of Many-One Reductions from PCP \\
        \hline
        Carneiro, 2019 \cite{carneiro2018formalizing} &
        Lean &
        Partial Recursive Functions &
        Mathlib Computability Library (Universal Function, Rice's Theorem, Halting Problem) \\
        \hline
        Forster et al., 2020 \cite{forster2020verified} &
        Rocq &
        Multi-tape TMs &
        Multi-Layered Abstraction Framework (L0-L1-L2-L3) by using Hoare-like Reasoning Style \\
        \hline
        Catt and Norrish, 2021 \cite{catt2021formalisation} &
        $\text{HOL4}$ &
        $\lambda$-Calculus, Recursive Functions & 
        Kolmogorov Complexity (Kolmogorov Complexity Invariance Theorem and Kolmogorov--Kraft Inequalities) \\
        \hline
        Forster et al., 2022 \cite{forster2022synthetic} & 
        Rocq & 
        Synthetic Model & 
        Kolmogorov Complexity (Nonrandom Numbers and Uncomputability of Kolmogorov Complexity) \\
        \hline
        Dalvit and Thiemann, 2022 \cite{dalvit2022verified} &
        Isabelle/$\text{HOL}$ &
        Single-tape and Multi-tape TMs (Deterministic and Nondeterministic) &
        Verified Multi-to-Single-Tape Translation with $O(f(n)^2 + n)$ Running Time \\
        \hline
        Forster et al., 2023, 2024 \cite{forster2023oracle,kirst2024kleenepost} &
        Rocq &
        Synthetic Model (Oracle Computability) &
        Turing Reducibility, Kleene--Post Theorem, Post's Theorem and the Arithmetical Hierarchy \\
        \hline
        Dudenhefner, 2025, 2026 \cite{dudenhefner2025matching, dudenhefner2026matching} &
        Rocq &
        Synthetic Model &
        Undecidability of Higher-Order $\beta$-Matching (Library of Undecidable Problems) \\
        \hline
        Milovanov, 2026 \cite{milovanov2026kolmogorov} &
        Lean &
        Mathlib Computability Library &
        Kolmogorov Complexity (Incompressibility, Uncomputability, Solomonoff Induction); Software Library \\
        \hline
        bbchallenge Collaboration, 2026 \cite{bbchallenge2025bb5} &
        Rocq &
        Single-tape TMs (5 states, 2 symbols) &
        Fifth Busy Beaver Value $S(5)$ by Exhaustive Certified Halting Analysis \\
\end{xltabular}
}

\section{Towards Formal Complexity Theory}\label{sec:complexity}

The equivalence in expressive power of several formal models of computation, including Turing machines, the $\lambda$-calculus and partial recursive functions, is a mathematical result. The Church-Turing Thesis (CTT) makes the further, informal claim that these equivalent formal notions capture the intuitive concept of effective calculability \cite{church1936,turing1936,dershowitz2011formalization}. The thesis therefore concerns which functions are computable, rather than the resources required to compute them. The Extended Church-Turing Thesis (ECTT) introduces an efficiency requirement by asserting, in one common formulation, that computations naturally regarded as efficiently realisable can be simulated efficiently by a classical Turing-machine model \cite{aaronson2013quantum,dershowitz2011formalization}. A related model-comparative principle is the Invariance Thesis, according to which reasonable sequential models can simulate one another with at most polynomial overhead in time and constant-factor overhead in space \cite{vanemdeboas1990machine}. For a particular model, a mechanised invariance proof must bound the simulation overhead in both directions for the resources under consideration and the encodings used. For example, on computations with Boolean outputs, the weak call-by-value $\lambda$-calculus $L$ and Turing machines simulate one another with polynomial overhead in time and constant-factor overhead in space \cite{forster2020reasonable}. The time invariance result has been mechanised in Rocq \cite{forster2021invariance} and justifies the use of $L$ to define polynomial-time reductions in the mechanised proof of the Cook--Levin theorem \cite{gaher2021mechanising}.

This resource-sensitive perspective marks the transition from computability theory to computational complexity theory, shifting attention from whether a problem can be solved to how efficiently it can be solved. Complexity theory classifies problems according to their resource requirements, distinguishing, for example, between problems in $\text{P}$, conventionally regarded as a mathematical model of tractability, and problems requiring substantially larger asymptotic resources, such as those in $\text{EXP}\setminus\text{P}$. These classifications should not be identified directly with practical feasibility or infeasibility; rather, they provide robust asymptotic distinctions between computational resource bounds.

Mechanised complexity theory requires explicit reasoning about computational resources, whether by extending the computability frameworks discussed in the previous section or by studying resource bounds axiomatically, as in Asperti's machine-independent analysis of hierarchy theorems \cite{asperti2015reverse}. In developments based on explicit computational models, proofs of asymptotic complexity claims require measures of input size and computational cost and, where relevant, bounds on the growth of representations. In addition to proving correctness, one must bound the cost of computing a reduction \cite{gaher2021mechanising} or the overhead incurred by a simulation \cite{dalvit2022verified}.

\subsection{The Current Landscape of Formal Complexity Theory}

Formalisation efforts in complexity theory typically begin by defining resource-bounded complexity classes over explicit computational models. For uniform models such as Turing machines, this includes classes such as $\text{P}$, $\text{NP}$, $\text{EXP}$ and $\text{PSPACE}$. Although the informal definitions of these classes are concise, reusable mechanisations also require formal treatments of encodings, input size, machine execution, asymptotic bounds, reductions and simulations. Several important results have nevertheless been successfully mechanised, forming the beginnings of a machine-checked foundation for complexity theory.

The most prominent line of work concerns the formal verification of the Cook--Levin Theorem, which establishes that the Boolean satisfiability problem ($\text{SAT}$) is $\text{NP}$-complete. In the standard Turing-machine proof of $\text{NP}$-hardness, one fixes a polynomial-time nondeterministic Turing machine $M$ deciding an arbitrary language in $\text{NP}$ and maps each input $x$ to a Boolean formula $\varphi_x$ in conjunctive normal form ($\text{CNF}$). The construction must produce $\varphi_x$ in time polynomial in $|x|$ and ensure that $\varphi_x$ is satisfiable precisely when $M$ has an accepting computation on $x$. Because many intermediate details are compressed in informal presentations, the theorem provides an informative test case for mechanised complexity theory.

Formalisations of the Cook--Levin Theorem illustrate how the choice of computational model shapes both the construction of the reduction and the proof of its running-time bound. In what follows, we use the terms fidelity-first and abstraction-first as an analytical classification within this survey. Fidelity-first developments remain close to explicit machine models, whereas abstraction-first developments carry out substantial parts of the construction within a higher-level, compositional computational framework.

The initial mechanised proof by Gamboa and Cowles \cite{gamboa2004mechanical} was implemented in the ACL2 theorem prover. This project follows a predominantly fidelity-first approach by formalising nondeterministic Turing machines and verifying the correctness of the classical translation from bounded machine computations to Boolean formulae. In particular, it proves that the generated expression is satisfiable if and only if the machine has a valid accepting computation. Since ACL2 did not provide a suitable mechanism for measuring the evaluation costs of the translation functions, the authors introduced auxiliary cost-tracking functions that returned both the ordinary result and a measure of the cost of computing it. For each such function, they proved that the companion function produced the same result as the original and established an upper bound on its cost. The development is notable for making explicit many correctness details that are normally omitted or only sketched in textbook presentations. Its timing analysis, however, remains separate from the Turing-machine model underlying the Cook--Levin statement, and therefore does not provide a fully integrated mechanisation of polynomial-time reducibility.

More recently, Balbach \cite{balbach2023cook} introduced a fidelity-first formalisation within Isabelle/$\text{HOL}$. Following the textbook presentation in Computational Complexity: A Modern Approach \cite{arora2009computational}, Balbach used deterministic multi-tape Turing machines for both the complexity-theoretic definitions and the running-time analysis. To support the reduction, the development first establishes that every polynomial-time multi-tape computation can be simulated by a polynomial-time two-tape oblivious Turing machine. Since the head movements of an oblivious machine depend only on the input length, its computation has a sufficiently regular structure to support a uniform encoding into $\text{CNF}$ formulae. The development remains deliberately elementary and machine-level, although it introduces reusable Turing machines and lightweight compositional mechanisms for sequencing, branching and iteration in order to manage the substantial low-level proof effort.

In contrast, G\"aher and Kunze \cite{gaher2021mechanising} mechanised the theorem in Rocq using an abstraction-first strategy. They used the weak call-by-value $\lambda$-calculus $L$ as their primary model of computation for formalising polynomial-time computability, $\text{NP}$ and polynomial-time reductions. Cost analysis was supported by a certifying extraction framework \cite{forster2019certifying} that translates suitable high-level Rocq functions into $L$ terms, establishes their computability and generates recurrence inequalities describing their running times. The authors first derive bounds in terms of abstract size measures, such as list length, and then show that the resulting running times are polynomially bounded in the size of the input encoding in $L$.

Despite the advantages of $L$ for programming and compositional verification, Turing machines remain an important intermediate model in this development. A Turing-machine transition has a local operational structure: each step changes only a bounded portion of a configuration. This locality makes computation tableaux particularly amenable to encoding by Boolean constraints. By contrast, $\lambda$-calculus reduction involves variable binding and substitution and can induce non-local changes in term structure. A direct encoding is not impossible, but it would make the construction and its mechanised correctness proof considerably less direct.

The authors therefore adopt a hybrid strategy. All reduction functions are implemented and analysed in $L$, while Turing machines serve as intermediate models in the reduction chain, allowing their local computational structure to be exploited in the tableau-based encoding. According to G\"aher and Kunze \cite{gaher2021mechanising}, theirs is the first mechanisation of a structural complexity-theoretic theorem that includes a running-time analysis with respect to a reasonable computational model, without additional axioms.

These three Cook--Levin developments occupy distinct positions along the dimensions of operational fidelity, compositionality and cost semantics. The ACL2 development verifies the detailed classical encoding and accompanying cost functions, but does not fully internalise those costs within its Turing-machine model. The Isabelle/$\text{HOL}$ development maximises operational fidelity by conducting the definitions, simulations and running-time analysis at machine level. The Rocq development gains compositionality from $L$ and certifying extraction, while using verified connections to Turing machines where local operational behaviour is especially useful. Together, they illustrate the importance of combining an appropriate cost model with mechanisms for transferring correctness and resource bounds between levels of abstraction.

A recent Lean development by Senellart and Gnatenko \cite{senellart2026descriptive} takes a third route, through descriptive complexity. Decision problems are formalised as isomorphism-invariant properties of finite structures, and complexity classes are defined by logical characterisations. Membership is established by definability and hardness by first-order reductions. The development proves Cook--Levin in a machine-free form and also shows that $\text{SAT}$ and bounded nondeterministic Turing-machine acceptance are interreducible under first-order reductions on finite structures. The authors report 73 completeness results for 68 problems or problem families across 14 classes, together with results such as $\text{NL} = \text{coNL}$ and the Abiteboul--Vianu theorem. In terms of our three dimensions, logical definability takes the place of explicit cost semantics, and the connection with the relevant machine model is established at the level of the class. The development also covers space-bounded classes, proving, for example, that directed reachability is $\text{NL}$-complete under order-invariant first-order reductions.

For mechanised proofs involving asymptotic time or space bounds, reusable libraries provide a means of stating and combining estimates. Iqbal et al. \cite{iqbal2019formalization} developed $\text{HOL4}$ definitions for Big-O ($O$), Big-Theta ($\Theta$), Big-Omega ($\Omega$), Little-o ($o$) and Little-omega ($\omega$), and formally verified a range of associated properties, including the transitivity of $O$ and the symmetry of $\Theta$. Such results allow bounds established for individual algorithms to be used in subsequent complexity proofs.

A parallel line of research addresses intractability through the formalisation of reductions and hardness proofs. Kreuzer and Nipkow \cite{kreuzer2023verification} used Isabelle/$\text{HOL}$ to verify reduction functions underlying $\text{NP}$-hardness results for the Closest Vector Problem ($\text{CVP}$) and the Shortest Vector Problem ($\text{SVP}$) in the infinity norm. According to Kreuzer and Nipkow \cite{kreuzer2023verification}, this was the first formalisation of hardness proofs for lattice problems, which play a foundational role in lattice-based cryptography. The work considers two principal reduction chains: $\text{Subset Sum}$ to $\text{CVP}$, and $\text{Partition}$ to Bounded Homogeneous Linear Equations ($\text{BHLE}$), followed by $\text{BHLE}$ to $\text{SVP}$. By making the reduction functions and their correctness conditions explicit, the mechanisation uncovered and corrected several errors and omissions in established proofs. The polynomial-time behaviour of the reductions was analysed separately in the paper but was not itself formalised in Isabelle/$\text{HOL}$.

In addition to these concrete formalisations, some projects adopt a more abstract approach to complexity theory. Asperti's Reverse Complexity programme \cite{asperti2015reverse} aims to identify the abstract logical principles underlying complexity-theoretic arguments and to develop a machine-independent, axiomatic account of the field. A central component is an abstract bounded evaluator that represents the result of running a program on an input within a specified resource bound, returning either a result or a distinguished failure value. Within this bounded applicative framework, one can formulate resource-bounded classes, constructibility conditions and diagonal arguments without committing initially to a particular machine model.

The programme includes Asperti's investigation in Matita of the classical time and space hierarchy theorems \cite{hartmanis1965computational,stearns1965hierarchies,asperti2015reverse} and his mechanised proof of the Borodin--Trakhtenbrot gap theorem \cite{borodin1972computational,asperti2013formal}. It also investigates which closure, evaluation and constructibility assumptions are genuinely required by such results. Turing machines provide an important concrete reference point for the framework, particularly when analysing the cost of bounded interpretation. Asperti and Ricciotti \cite{asperti2015formalization} identified the verification of the abstract axioms for concrete cost models as a further goal of the programme.

Implicit computational complexity offers a further machine-independent perspective, in which complexity classes are characterised by restrictions on programming languages or type systems rather than by explicit resource bounds. Glover and Hoffmann \cite{glover2026lfpl} mechanise in Istari the core metatheory of Hofmann's language LFPL, whose affine type system enforces non-size-increasing computation. Their soundness proof gives explicit polynomial bounds on evaluation cost in the big-step semantics of the extended language LFPL$^{+}$, and their completeness proof simulates polynomial-time Turing machines in LFPL using a stack to represent the output in the general case. Such characterisations move part of the cost analysis into the type system and may therefore complement the extraction-based approach discussed above.

Non-uniform computation and circuit complexity have likewise begun to be formalised. Thiemann \cite{thiemann2022clique} formalised in Isabelle/$\text{HOL}$ a simplified version of Gordeev's proof of a superpolynomial lower bound on the size of monotone circuits for Clique. Harfi and Shafei \cite{harfi2026shannon} formalised in Rocq an operational semantics for straight-line Boolean circuits, a verified normalisation procedure that preserves denotation and gate count, and a quantitative form of Shannon's counting lower bound showing that almost all Boolean functions require circuits of size $\Omega(2^n/n)$. Schlesinger's Lean development \cite{schlesinger2026complexitylib} proves that the circuit and advice characterisations of $\text{P/poly}$ are equivalent and that logspace-uniform polynomial-size circuit families characterise $\text{P}$. This library also includes $\mathrm{NPSPACE}=\mathrm{PSPACE}$ and the Sipser--Lautemann inclusion $\mathrm{BPP}\subseteq\Sigma_2^{\mathrm{P}}\cap\Pi_2^{\mathrm{P}}$. In counting complexity, Liu, Meng and Wang \cite{liu2026holant} provide a Lean formalisation of a complexity dichotomy for Boolean Holant problems with algebraic complex-valued signatures. 
 
Taken together, these projects form a representative but still incomplete body of mechanised complexity theory. They cover several major forms of complexity-theoretic reasoning, including $\text{NP}$-completeness, resource analysis, machine simulations, asymptotic reasoning, hardness reductions, hierarchy arguments, gap phenomena, descriptive and implicit characterisations of complexity classes, and circuit lower bounds.  At the same time, much of the supporting infrastructure remains project-specific. This uneven landscape reflects greater difficulties in representing, analysing and transferring computational cost within formal systems.

Table \ref{tab:comprehensive-projects} compares the main complexity-theory formalisation projects.

{\small
\renewcommand{\arraystretch}{1.4}
\begin{xltabular}{\linewidth}{
    >{\RaggedRight\arraybackslash}p{3.6cm}
    >{\RaggedRight\arraybackslash}p{2.2cm}
    >{\RaggedRight\arraybackslash}X
}
    \caption{Comparative Summary of Formalisation Projects in Complexity Theory}
    \label{tab:comprehensive-projects}\\
    \hline
    \textbf{Authors / Year} & \textbf{Theorem Prover} & \textbf{Major Contributions} \\
    \hline
    \endfirsthead
    \multicolumn{3}{l}{\textit{Table~\ref{tab:comprehensive-projects} (continued)}}\\
    \hline
    \textbf{Authors / Year} & \textbf{Theorem Prover} & \textbf{Major Contributions} \\
    \hline
    \endhead
    \hline
    \endlastfoot
Gamboa and Cowles, 2004 \cite{gamboa2004mechanical} &
    ACL2 &
    Earliest Cook--Levin mechanisation surveyed. Verified the translation from nondeterministic Turing-machine computations to Boolean formulae and bounded its cost separately using auxiliary ACL2 functions. \\
\hline
            
            Asperti, 2013 \cite{asperti2013formal} and 2015 \cite{asperti2015reverse} &
    Matita &
    Developed the Reverse Complexity programme, formalising the Borodin--Trakhtenbrot gap theorem and analysing the assumptions underlying the hierarchy theorems. \\
\hline
            Iqbal et al., 2019 \cite{iqbal2019formalization} &
            $\text{HOL4}$ &
            Formalisation of five fundamental asymptotic notations \\
            \hline
            
            G{\"a}her and Kunze, 2021 \cite{gaher2021mechanising} & 
            Rocq & 
            Mechanised the Cook--Levin theorem using an Abstraction-first approach via the reasonable model L (call-by-value $\lambda$-calculus).\\
            \hline
Thiemann, 2022 \cite{thiemann2022clique} &
    Isabelle/$\text{HOL}$ &
    Superpolynomial lower bound on the size of monotone circuits for Clique, following a simplified version of Gordeev's proof. \\
\hline
Balbach, 2023 \cite{balbach2023cook} &
    Isabelle/$\text{HOL}$ &
    Provided a fidelity-first formalisation of Cook--Levin based on multi-tape Turing machines, using a two-tape oblivious verifier in the $\text{NP}$-hardness proof. \\
\hline
            Kreuzer and Nipkow, 2023 \cite{kreuzer2023verification} &
    Isabelle/$\text{HOL}$ &
    First formal verification of the reduction functions used in the $\text{NP}$-hardness proofs for CVP and SVP in the infinity norm, correcting errors in earlier proofs. \\
\hline
            Glover and Hoffmann, 2026 \cite{glover2026lfpl} &
            Istari &
            Mechanisation of LFPL, an implicit characterisation of polynomial-time computable functions.\\
            \hline
            Senellart and Gnatenko, 2026 \cite{senellart2026descriptive} &
            Lean &
            Descriptive-complexity approach: Cook--Levin via first-order reductions, 73 completeness results across 14 classes, $\text{NL} = \text{coNL}$.\\
            \hline
            Harfi and Shafei, 2026 \cite{harfi2026shannon} &
            Rocq &
            Boolean circuit semantics, verified exact-cost normalisation and a quantitative Shannon lower bound.\\
            \hline
Schlesinger, 2026 \cite{schlesinger2026complexitylib} &
    Lean &
    Proved the equivalence of the circuit and advice characterisations of $\text{P/poly}$ and characterised $\text{P}$ by logspace-uniform polynomial-size circuit families. \\
\end{xltabular}
}

\subsection{Technical Obstacles}

The formalisation of complexity theory faces substantial, interconnected obstacles arising both from the nature of computational cost and from the fragmented state of theorem-proving ecosystems. Turing machines remain a standard reference model because their transition semantics provide explicit notions of time and space. Their low-level structure, however, presents significant challenges for mechanisation. Formalising non-trivial machines requires managing states, transition functions, tape encodings and invariants, often leading to lengthy proofs that are difficult to compose and maintain. Layered programming frameworks and machine combinators reduce this burden, but do not eliminate the underlying operational detail.

A second major obstacle is the connection between high-level computational models and cost semantics. Models such as the $\lambda$-calculus or recursive functions support compositional definitions and are often more convenient for computability-theoretic reasoning. Their natural operations, however, do not automatically correspond to the time and space measures used in classical machine-based complexity theory.

A $\beta$-reduction step is a finite syntactic operation, but counting each such step as having unit cost does not by itself provide a machine-realistic cost model. Substitution may duplicate terms, intermediate expressions may grow substantially, and concrete implementations commonly use closures, environments or sharing rather than literal syntactic substitution. Interpreting a bound on $\beta$-steps as a machine-time bound therefore requires a quantitative connection between the two models, such as a verified simulation. Time and space must also be treated separately: the number of reduction steps does not by itself determine the maximum size of intermediate terms, closures or environments. For $L$, the size of the largest intermediate term is a reasonable space measure for classes such as $\text{PSPACE}$ \cite{forster2020reasonable}, but sublinear classes such as $\text{LOGSPACE}$ require a finer, log-sensitive measure that does not charge for the input itself \cite{balabonski2026space}.

Representation size creates a further source of proof obligations. Complexity bounds are expressed in terms of the size of an input representation, rather than only the semantic value of the input. A natural number represented in unary, binary, by a chosen tape encoding or as a $\lambda$-term may therefore give rise to substantially different complexity bounds. Formal developments must specify their encodings, prove that they preserve the intended semantics and establish bounds on the sizes of outputs and relevant intermediate representations.

These obligations are particularly important for polynomial-time reductions. An extensionally correct reduction is not necessarily a polynomial-time reduction: the proof must additionally establish that the reduction function can be computed within polynomial time and, where this does not already follow from the underlying cost model, that its output representation has polynomially bounded size. For composite reductions, resource estimates and representation-size bounds must be propagated through each stage and combined using formal closure properties of polynomials or asymptotic relations.

The non-local structure of the $\lambda$-calculus also complicates some structural reductions. In proofs such as Cook--Levin, Turing machines are useful because each transition changes only a bounded part of a configuration and can therefore be represented by local Boolean constraints. Directly encoding binding, substitution and changes in term structure generally requires more involved global invariants. This does not make such encodings impossible, but it often makes Turing machines or other local transition systems valuable intermediate models.

Finally, the field is affected by library fragmentation. Formalisation efforts are distributed across ACL2, Isabelle/$\text{HOL}$, $\text{HOL4}$, Lean, Matita, Rocq, Istari and other systems, each with different foundations, computational models and supporting libraries. Dedukti supports proof exchange between proof assistants by providing a common logical framework in which their proofs can be represented and checked \cite{assaf2016dedukti,saillard2013dedukti,thire2020interoperability}. Nevertheless, the ability to exchange or check proofs does not by itself provide source-level reuse of executable definitions, semantic libraries, automation or cost analyses. Foundational components such as encodings, machine semantics, asymptotic relations and reduction frameworks therefore often have to be reconstructed in each proof assistant.

Collectively, these obstacles reveal a persistent trade-off between operational precision and proof scalability. They also point towards a coherent research agenda centred on verified translations between computational models, compositional cost semantics and reusable formal infrastructure.

\subsection{Emerging Opportunities}

A central opportunity lies in developing verified connections through which computations and resource bounds can be transported reliably between different levels of abstraction. The objective is not to replace operational models with more abstract ones, but to combine the compositional advantages of higher-level formalisms with the explicit cost semantics supplied by foundational machine models.

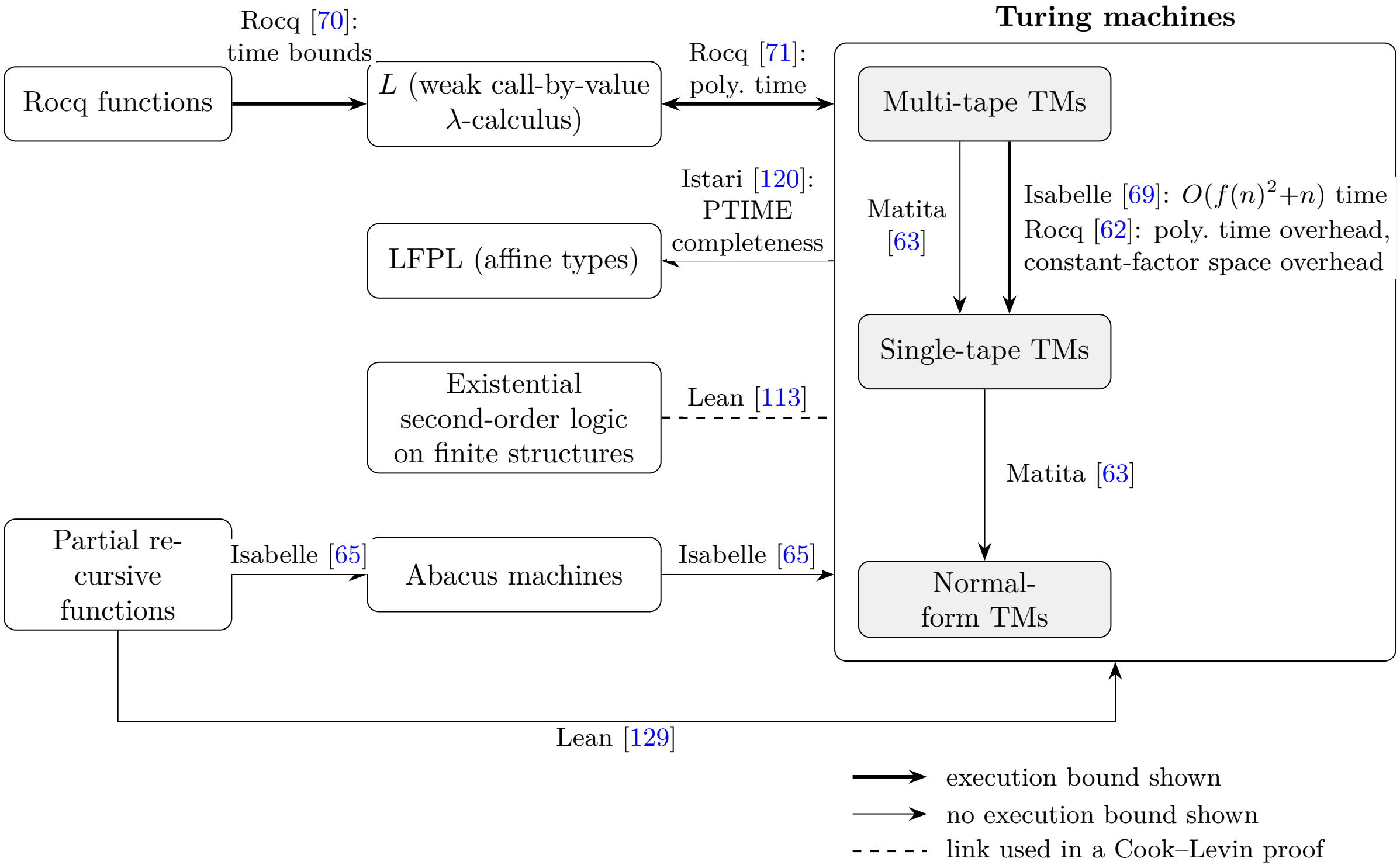
\begin{figure}[htbp]
\centering
\resizebox{\linewidth}{!}{
\begin{tikzpicture}[
  font=\small,
  model/.style={draw, rounded corners, align=center, minimum height=9mm, text width=2.5cm, fill=white},
  wide/.style={model, text width=3.3cm},
  tmnode/.style={model, text width=2.8cm, fill=gray!12},
  proved/.style={-{Stealth[length=2.2mm]}, very thick},
  corr/.style={-{Stealth[length=2.2mm]}, thin},
  link/.style={thick, dashed},
  lab/.style={font=\footnotesize, align=center, fill=white, inner sep=1.5pt}
]
  % Turing machines: the common reference model
  \node[tmnode] (mt) at (10.5,3.6)  {Multi-tape TMs};
  \node[tmnode] (st) at (10.5,0.6)  {Single-tape TMs};
  \node[tmnode] (nf) at (10.5,-2.4) {Normal-form TMs};
  \coordinate (boxr) at (15.2,0.6);
  \node[draw, rounded corners, inner sep=8pt, fit=(mt)(st)(nf)(boxr),
        label={[font=\small\bfseries]above:Turing machines}] (tm) {};

  % models translated into or out of Turing machines
  \node[model] (rocq) at (0,3.6)   {Rocq functions};
  \node[wide] (L)    at (4.8,3.6) {$L$ (weak call-by-value\\$\lambda$-calculus)};
  \node[wide] (lfpl) at (4.8,1.7) {LFPL (affine types)};
  \node[wide] (fo)   at (4.8,-0.2) {Existential\\second-order logic\\on finite structures};
  \node[wide] (ab)   at (4.8,-2.1) {Abacus machines};
  \node[model] (rf)   at (0,-2.1)  {Partial recursive\\functions};

  % edges into and out of Turing machines
  \draw[proved] (rocq) -- node[lab, above=4.5mm] {Rocq \cite{forster2019certifying}:\\time bounds} (L);
  \draw[proved, {Stealth[length=2.2mm]}-{Stealth[length=2.2mm]}] (L) -- node[lab, above] {Rocq \cite{forster2021invariance}:\\poly.\ time} (L -| tm.west);
  \draw[corr] (lfpl -| tm.west) -- node[lab, above] {Istari \cite{glover2026lfpl}:\\PTIME\\completeness} (lfpl);
  \draw[link] (fo) -- node[lab, above] {Lean \cite{senellart2026descriptive}} (fo -| tm.west);
  \draw[corr] (rf) -- node[lab, above] {Isabelle \cite{xu2013mechanising}} (ab);
  \draw[corr] (ab) -- node[lab, above] {Isabelle \cite{xu2013mechanising}} (ab -| tm.west);
  \draw[corr] (rf.south) -- ++(0,-1.1) -| node[lab, pos=0.25, below] {Lean~\cite{mathlibPartrecToTM2}} (tm.south);

  % translations between Turing-machine variants
  \draw[corr] ([xshift=-3mm]mt.south) --
    node[lab, left=1mm] {Matita\\\cite{asperti2015formalization}}
    ([xshift=-3mm]st.north);
  \draw[proved] ([xshift=3mm]mt.south) --
    node[lab, right=1mm, align=left] {Isabelle \cite{dalvit2022verified}: $O(f(n)^2{+}n)$ time\\[1pt]Rocq \cite{forster2020verified}: poly.\ time overhead,\\constant-factor space overhead}
    ([xshift=3mm]st.north);
  \draw[corr] (st) -- node[lab, right=2mm, align=left] {Matita \cite{asperti2015formalization}} (nf);

  % key
  \begin{scope}[shift={(8.9,-4.55)}, font=\footnotesize]
    \draw[proved] (0,0) -- (0.9,0);        \node[anchor=west] at (1.0,0) {execution bound shown};
    \draw[corr]   (0,-0.45) -- (0.9,-0.45); \node[anchor=west] at (1.0,-0.45) {no execution bound shown};
    \draw[link]   (0,-0.9) -- (0.9,-0.9);   \node[anchor=west] at (1.0,-0.9) {link used in a Cook--Levin proof};
  \end{scope}
\end{tikzpicture}
}
\caption{Verified translations between models of computation, with Turing machines as the common reference model. An arrow from $X$ to $Y$ denotes a mechanised translation or simulation of $X$ in $Y$, and a double-headed arrow denotes simulations in both directions. Each label names the proof assistant and the source, followed by a time or space bound where one is shown.}
\label{fig:translations}
\end{figure}

One important direction concerns reusable, verified translations between computational models. Figure~\ref{fig:translations} shows that such translations now exist between several pairs of models, but that they are proved in five different proof assistants, over different encodings, and in many cases without overhead bounds. Forster et al. \cite{forster2020verified} verified in Rocq a simulation of multi-tape Turing machines by single-tape machines and a universal Turing machine, both with polynomial time overhead and constant-factor space overhead. Dalvit and Thiemann \cite{dalvit2022verified} verified in Isabelle/$\text{HOL}$ that a multi-tape machine running in time $O(f(n))$ can be simulated by a single-tape machine in time $O(f(n)^2+n)$, where $n$ is the input length. Such results could be packaged as general interfaces that distinguish semantic preservation, encoding-size growth, time overhead and space overhead. Algorithms and reductions could then be developed using convenient multi-tape machines, while their relationship to standard reference models is handled by reusable simulation theorems rather than reconstructed for each application.

A related opportunity lies in the continued development of resource-aware semantics and extraction mechanisms for higher-level languages. The weak call-by-value $\lambda$-calculus $L$ combines compositional programming with explicit measures of evaluation cost that have been related to Turing-machine computation. Certifying extraction already permits suitable Rocq functions to be translated into $L$ together with correctness results and recurrence inequalities describing their running times \cite{forster2019certifying,gaher2021mechanising}. Further work could improve the automation of recurrence solving, representation-size analysis and space accounting, while deriving asymptotic bounds that remain concise enough to be inspected and reused.

The mechanised time-invariance theorem for $L$ already relates the running times of computations on Boolean strings in $L$ and on Turing machines \cite{forster2021invariance}. Libraries could make this theorem easier to apply to other data types by providing verified encodings with bounds on their size and conversion cost. A further goal is to mechanise the constant-factor space bound established by Forster, Kunze and Roth \cite{forster2020reasonable} and make both results available through a common interface. This would allow algorithms developed through higher-level functional programming to retain a formally verified connection to foundational machine models.

A further direction concerns the relationship between abstract and operational approaches. The Reverse Complexity programme seeks to identify machine-independent principles underlying resource-bounded reasoning, whereas concrete machine and calculus formalisations provide explicit operational semantics. A verified instantiation mechanism could establish that a particular computational model satisfies the axioms of an abstract complexity framework. Structural results such as hierarchy or gap theorems could then be proved once at the abstract level and transferred to each verified concrete instance \cite{asperti2015reverse,asperti2013formal}.

A broader mechanised theory must also encompass models and classes beyond deterministic, uniform time complexity. Schlesinger's Lean development \cite{schlesinger2026complexitylib} already treats circuit families, uniformity, advice, size and depth. A further step would be to relate the circuit models used in the Isabelle and Rocq lower bounds \cite{thiemann2022clique,harfi2026shannon} to this framework through verified translations that bound the increase in circuit size and preserve restrictions such as the use of monotone gates. Descriptive characterisations \cite{senellart2026descriptive} and implicit characterisations \cite{glover2026lfpl} offer further routes to classes whose machine-based definitions are cumbersome to mechanise. Space-bounded, nondeterministic, probabilistic, counting and parameterised complexity introduce further semantic and resource-sensitive requirements. Progress need not begin with major open separation problems: verified equivalent characterisations, closure properties, complete problems, canonical reductions and model-transfer results would already provide substantial shared infrastructure.

These directions share a common requirement: abstractions that support compositional reasoning while preserving explicit information about representations, computational resources and simulation overheads.

\subsection{Enabling Infrastructure}

Realising these opportunities will require more than new mathematical formalisations. Progress will also depend on infrastructure for proof automation, formal-data extraction, reusable library construction and interoperability between theorem-proving environments. Such infrastructure cannot replace the conceptual work involved in defining computational models and resource measures, but it can reduce the substantial proof-engineering burden associated with encodings, operational semantics and cost analyses.

Machine-learning-assisted premise selection, proof-step generation and proof search offer one route towards greater scalability \cite{li2024survey,yang2023leandojo}. LeanDojo, for example, provides open tools for extracting formal proof data, interacting programmatically with Lean and training retrieval-augmented provers that select relevant premises from large libraries \cite{yang2023leandojo}. More recent systems use general-purpose language models as agents rather than training models specifically for formal mathematics. LEAP \cite{kung2026leap} is an agentic framework of this kind for Lean: the model decomposes a hard problem into subproblems, links the formal proof to an informal blueprint, and repeatedly revises its attempts in response to feedback from the Lean compiler. The authors report that LEAP solved all twelve formalised problems from the 2025 Putnam Competition. On Lean-IMO-Bench, their benchmark of olympiad-style problems, LEAP solved 42 of 60 problems (70\%) with two runs per problem. They also use it to formalise a subproblem from a research-level argument in combinatorics. These experiments leave open how well LEAP handles the encodings, machine constructions and cost analyses that dominate the developments surveyed here. Other work generates training data across several proof assistants, including Rocq and Lean, rather than for a single system \cite{thakur2026proofwala}, which matters for a field whose results are spread across many provers. Interactive theorem provers provide a controlled environment in which generated proof steps can be checked against the underlying logic, allowing learning-based methods to assist proof development without weakening the requirement that completed proofs be machine checked.

Autoformalisation may provide complementary support by translating informal mathematical statements and arguments into formal, machine-verifiable representations \cite{li2024survey}. Using large language models with the Megalodon proof checker, Urban \cite{urban2026130k} reports producing about 130,000 lines of formal text in two weeks while formalising material from Munkres's \emph{Topology}. Successful proof checking, however, establishes only the correctness of a proof relative to the formal statement supplied to the prover; it does not guarantee that this statement faithfully captures the intended informal meaning. The effectiveness of learning-based methods is also limited by the availability and uneven distribution of formal data, particularly aligned informal-formal examples. Their value must therefore be assessed through semantic fidelity and generalisation, as well as proof-success rates.

Tools for organising large formalisation projects are a further form of support, for human and machine contributors alike. Such projects are increasingly planned through blueprints: informal documents that break a target theorem into definitions and lemmas, record the dependencies between them, and track which have been formalised. LeanArchitect \cite{zhu2026leanarchitect} generates blueprints directly from Lean code. Definitions and theorems are annotated in the source, and dependency and proof-status information is inferred from the Lean environment, so that the blueprint remains synchronised with the formalisation instead of being maintained by hand. The authors convert several existing large blueprint projects, report that the tool exposes inconsistencies in them, and present a case study in which human and AI contributors work from a shared blueprint. A mechanised complexity theory would involve long dependency chains of encodings, simulations and reductions, which is precisely the structure that blueprints are designed to make visible and to divide among contributors.

Equally important is the construction of reusable libraries for computability and complexity theory. Existing results are distributed across ACL2, Isabelle/HOL, HOL4, Lean, Matita, Rocq, Istari and other systems, often using different representations, computational models and conventions for measuring cost. Curated libraries of encodings, machine semantics, asymptotic relations, reductions and simulation theorems would allow new developments to build upon shared foundations rather than reconstructing basic infrastructure. The Lean Computer Science Library (CSLib) \cite{barrett2026cslib} is a recent step in this direction. Modelled on Mathlib, it aims to collect computer-science definitions, results and verified code in a single community library that supports both manual and AI-aided verification. Its initial content comprises operational semantics, program equivalences, several automata models, a linear logic and elementary sorting and searching algorithms, together with a monadic interface for counting the cost of computations. The original roadmap listed complexity theory among the topics for 2027, and the library already includes formalisations of the $\lambda$-calculus and of multi-tape Turing machines with explicit time and space bounds.\footnote{See the CSLib repository at \url{https://github.com/leanprover/cslib}.} CSLib thus provides a natural home for shared definitions such as the encodings and first-order reductions developed by Senellart and Gnatenko \cite{senellart2026descriptive} in their descriptive-complexity library.

Dedukti and OpenTheory illustrate complementary approaches to interoperability. Dedukti provides a common logical framework in which proofs originating from different logical systems can be translated and independently checked \cite{assaf2016dedukti,saillard2013dedukti}. OpenTheory instead supports packaged theory exchange between closely related provers in the HOL family, using a standard library as a common interoperability contract \cite{hurd2011opentheory}. Interoperability between automated and interactive provers is also being pursued. Bodingbauer et al. \cite{bodingbauer2026vampire} reconstruct and check in Lean proofs found by the Vampire automated theorem prover in first-order logic with equality, so that Vampire's output need not be trusted. Their benchmark experiments demonstrate the feasibility of this reconstruction, a step towards using Vampire to discharge first-order subgoals in interactive Lean proofs. These projects demonstrate the possibility of cross-system proof reuse, but also show that proof translation alone does not resolve differences in definitions, libraries, automation or semantic conventions.

For complexity theory, interoperability must additionally preserve information about encodings, input-size measures and resource bounds. Proof-assistant-independent specifications of interfaces for asymptotic relations, polynomial-time reductions, computational simulations and the transport of cost bounds could make assumptions more explicit and reduce duplication across projects.

Advances in automation, formal data, reusable libraries and interoperability would therefore provide essential support for a more cumulative and scalable programme of mechanised computability and complexity theory.

\section{Conclusion}\label{sec:conclusion}

This survey has examined the mechanisation of computability and complexity theory through three closely related dimensions: operational fidelity, compositionality and cost semantics. The balance among these dimensions varies across the approaches surveyed. Turing machines provide explicit and widely recognised accounts of time and space, but impose substantial low-level proof obligations. $\lambda$-calculus-based frameworks support more compositional programming and reasoning, while verified simulations allow bounds on evaluation costs to be transferred to conventional machine models. Synthetic approaches can substantially reduce the overhead of computability-theoretic arguments, although they do not by themselves supply measures of running time or space usage.

The surveyed developments make this trade-off concrete. Machine-level developments pay for their precision in composition, since every combined construction requires explicit reasoning about tapes and steps.  
Synthetic computability allows reductions to be composed without tracking their running times, while logical and axiomatic approaches can characterise complexity classes without counting machine steps. In the Rocq proof of the Cook--Levin theorem \cite{gaher2021mechanising}, the reduction functions are implemented and their running times analysed in $L$. The verified polynomial-time equivalence of $L$ and Turing machines relates these bounds to the conventional machine model. Forster et al. \cite{forster2020verified} prove constant-factor space overhead for both their multi-tape to single-tape simulation and their universal machine. The circuit lower bounds surveyed here concern circuit size without a uniformity requirement. Figure~\ref{fig:translations} shows verified translations across five proof assistants, with overhead bounds reported for only some of them.

Mechanised computability theory has consequently reached a comparatively mature state, encompassing universal machines, undecidability results, reduction frameworks and substantial libraries based on several computational models. Mechanised complexity theory is less developed, but existing formalisations of Cook--Levin, resource-bounded simulations, asymptotic reasoning, hierarchy and gap theorems, hardness reductions, descriptive and implicit characterisations of complexity classes, and circuit lower bounds demonstrate that significant resource-sensitive results can be verified. At the same time, these projects reveal that functional correctness is only one component of a complexity-theoretic formalisation. In a chain of reductions or simulations, the proof must also specify the representations and input-size measures and show how the relevant bounds on running time, space usage, output growth or simulation overhead compose.

The central challenge is therefore not simply to formalise more individual theorems, but to develop reusable mechanisms for connecting levels of computational abstraction and proving how resource bounds transfer between them. Verified translations between computational models, compositional cost semantics, abstract frameworks with certified concrete instances, and shared libraries for encodings, reductions and asymptotic reasoning would allow results to accumulate more systematically. Proof automation, formal-data infrastructure and interoperability can support this programme, but they cannot replace the mathematical and semantic work required to define and justify appropriate cost models.

A mature mechanised foundation for complexity theory remains a long-term objective rather than an immediate consequence of existing developments. Progress towards it would nevertheless provide important benefits: greater assurance in technically intricate proofs, clearer accounts of the assumptions underlying complexity results, and reusable tools for developing more systematic treatments of circuit and space-bounded complexity and for extending existing formalisations of probabilistic and counting complexity. More generally, the emerging literature suggests that the future of formal complexity theory lies not in choosing between operational precision and high-level abstraction, but in constructing verified bridges that combine them.

\section*{Acknowledgements}
We thank John Hitchcock for reading an earlier draft of this survey and for his helpful feedback.

\bibliographystyle{sn-aps}
\bibliography{formalizationSurvey}

\end{document}